\documentclass[11pt]{article}

\newif\ifanon
\anonfalse

\usepackage[margin=1in]{geometry}
\usepackage[T1]{fontenc}
\usepackage{lmodern,microtype}
\usepackage{amsmath,amssymb,amsthm}
\usepackage{xcolor,tikz}
\definecolor{ink}{HTML}{174763}
\definecolor{accent}{HTML}{087361}
\usepackage[colorlinks=true,linkcolor=blue!55!black,citecolor=green!35!black,urlcolor=blue!55!black]{hyperref}
\usepackage{orcidlink}
\usepackage[capitalize,nameinlink,noabbrev]{cleveref}

\hypersetup{pdftitle={Average-Case Hardness of Planted k-XOR and k-SUM in AC0 with Applications to Fine-Grained Cryptography}}
\newtheorem{theorem}{Theorem}[section]
\newtheorem{lemma}[theorem]{Lemma}

\newtheorem{corollary}[theorem]{Corollary}

\newcommand{\AC}{\mathsf{AC}}
\newcommand{\kXOR}{k\text{-}\mathsf{XOR}}
\newcommand{\kSUM}{k\text{-}\mathsf{SUM}}
\newcommand{\F}{\mathbb{F}}
\newcommand{\Z}{\mathbb{Z}}
\newcommand{\E}{\mathbb{E}}
\newcommand{\1}{\mathbf{1}}
\DeclareMathOperator{\size}{size}
\newcommand{\OV}{k\text{-}\mathsf{OV}}

\newif\ifshowcomments
\showcommentstrue
\ifshowcomments
\newcommand{\note}[1]{[{\footnotesize\sffamily\color{magenta}\textbf{Haoxing:} #1}]}
\newcommand{\cans}[1]{[{\footnotesize\sffamily\color{blue}\textbf{Answer:} #1}]}
\else
\newcommand{\note}[1]{}
\newcommand{\cans}[1]{}
\fi

\title{Average-Case Hardness of Planted $\kXOR$ and $\kSUM$ in $\AC^0$\\[0.2em] with Applications to Fine-Grained Cryptography}
\ifanon
  \author{}
\else
  \hypersetup{pdfauthor={Haoxing Lin}}
  \author{
    Haoxing Lin\,\orcidlink{0000-0001-9594-1871}\thanks{%
      This work was supported by the National Research Foundation, Singapore, under its NRF Fellowship programme, award no.~NRF-NRFF14-2022-0010.%
    }\\[0.3em]
    \normalsize National University of Singapore\\
    \normalsize \texttt{haoxingl@comp.nus.edu.sg}
  }
\fi
\date{}

\begin{document}
\maketitle

\begin{abstract}
We study the circuit size needed to distinguish a uniform list of $n$ strings of $m$ bits each from one with a planted $\kXOR$ or $\kSUM$ solution. We choose $k$ positions uniformly at random and sample the list uniformly subject to the chosen entries having zero XOR or zero sum modulo $2^m$, respectively. For every fixed depth $d$ and growing $k=n^{o(1)}$, circuits of size at most $n^{c_d k}$ have advantage at most $n^{-c_d k}$ for some $c_d>0$. This holds for every $m$ and both parities of $k$. At $m=\lceil 2k\log n\rceil$, it gives unconditional worst-case lower bounds of $n^{\Omega_d(k)}$ for both problems, including $\kXOR$ for even $k$.
For $m=n$ and $k=\lceil(\log n)^2\rceil$, the planted distribution on $n^2$ bits is exactly $(k-1)$-wise independent and fools $\AC^0$ at every fixed depth, answering a question of Degwekar, Vaikuntanathan and Vasudevan (DVV).
The bound holds even when one planted position is public. For $\kXOR$, this proves DVV's sparse-secret assumption. Combining two of their constructions gives perfectly correct public-key encryption in $\AC^0$ with unconditional IND-CPA security against depth-$d$ circuits of size up to $2^{\eta_d(\log\lambda)^3}$, where $\lambda$ is the security parameter and $\eta_d>0$ depends only on the fixed depth $d$.

\end{abstract}

\section{Introduction}\label{sec:intro}

Start with a list of $n$ independent uniform binary strings. Choose $k$ positions uniformly at random and replace one of the chosen strings by the XOR of the other $k-1$. The $k$ strings now have XOR zero, yet any $k-1$ of them are still independent and uniform. If we know all $k$ positions, we can check whether the first bits of the chosen strings have even parity. This test always accepts the planted list and accepts a uniformly random list with probability $1/2$. How large must a circuit be to distinguish the two distributions when the positions are hidden?

The same question arises in public-key cryptography. Let $A$ be a uniformly random binary matrix with $n-1$ columns. Independently of $A$, choose a uniformly random set of $k-1$ column indices and let $x\in\F_2^{n-1}$ be its indicator vector. Then $Ax$ is the XOR of the selected columns. We keep $x$ secret and give the circuit either $(A,Ax)$ or $(A,b)$, where $b$ is independently uniform. The public-key encryption scheme proposed by Degwekar, Vaikuntanathan and Vasudevan (DVV)~\cite[Sec.~5.5]{DVV} uses a sparse vector $x$ whose weight can vary. The secret subset must be small enough for the honest parties to compute the XOR in constant depth, yet large enough that $\AC^0$ circuits have negligible advantage in distinguishing $(A,Ax)$ from $(A,b)$.

We prove lower bounds that confirm DVV's sparse-secret assumption. For growing $k=n^{o(1)}$, every depth-$d$ circuit of size at most $n^{c_d k}$ has distinguishing advantage at most $n^{-c_d k}$, where $c_d>0$ depends only on the fixed depth $d$. This holds for a list with a planted $\kXOR$ solution and for the matrix problem with $k-1$ selected columns. The bound also applies to $\kSUM$ modulo a power of two.

\subsection{Planted zero sums}\label{sec:zero-sums}

All logarithms are base two and $[n]=\{1,\ldots,n\}$. Let $G=\F_2^m$ or $\Z_{2^m}$, with the usual $m$-bit representations. An input is an indexed list $X=(X_1,\ldots,X_n)$ in $G^n$.
Write $U$ for the uniform distribution on $G^n$. For $S\in\binom{[n]}k$, let $P_S$ be uniform subject to the equation
\[
   \sum_{i\in S} X_i=0.
\]
To sample from the planted distribution $P$, choose $S$ uniformly from $\binom{[n]}k$ and then draw $X$ from $P_S$. The circuit sees only $X$.

We use nonuniform Boolean circuits with unbounded fan-in AND and OR gates and negations only at the leaves. Size counts all non-input gates, and depth is the maximum number of such gates on a path from an input to the output. We write $\AC^0$ for circuit families of polynomial size and constant depth.
Our lower bounds allow each leaf to inspect an entire entry. Each leaf specifies an index $i\in[n]$ and a function $f\colon G\to\{0,1\}$ and outputs $f(X_i)$. For example, a leaf can read a single bit of $X_i$ or test whether all $m$ bits are zero.

For any two distributions $P$ and $Q$ on the same inputs, the advantage of a circuit $A$ in distinguishing them is
\[
   \Delta_A(P,Q)=\left|\Pr_{X\sim P}[A(X)=1]-\Pr_{X\sim Q}[A(X)=1]\right|.
\]
Our bounds also hold for randomized circuits. If the two acceptance probabilities differ by at most $\varepsilon$ for every fixed choice of the circuit's random bits, their averages over those bits also differ by at most $\varepsilon$.

\begin{theorem}[Planted $\kXOR$ and $\kSUM$]\label{thm:lists}
Fix an integer $d\ge1$ and put $c_d=1/(100d)$. Along every sequence $k\to\infty$ with $k=n^{o(1)}$, for all sufficiently large $n$ and all $m\ge1$, every circuit $A$ of depth at most $d$ satisfies
\begin{equation}\label{eq:goal}
    \size(A)\le n^{c_d k} \quad\Longrightarrow\quad \Delta_A(P,U)\le n^{-c_d k}.
\end{equation}
The bound holds for both $\kXOR$ and $\kSUM$ and both parities of $k$.
\end{theorem}

Once $n$ is sufficiently large in terms of $d$ alone, \eqref{eq:goal} holds for all $100d\le k\le n^{1/(7d)}$, including fixed even $k$ (\cref{sec:range}). We focus on growing $k=n^{o(1)}$ because exhaustive search then examines $\binom nk=n^{k-o(k)}$ candidate sets.

\paragraph{Worst-case complexity.} Let $\kXOR_{n,m,k}$ and $\kSUM_{n,m,k}$ ask whether a list has $k$ distinct positions whose entries sum to zero in the respective group. Every planted list has a solution. In a uniform list, each fixed set of $k$ positions gives a solution with probability $2^{-m}$, so the probability of any solution is at most $\binom nk 2^{-m}$. Thus at $m\ge\lceil\log\binom nk\rceil+1$, every exact circuit distinguishes $P$ from $U$ with advantage at least $1/2$. Both functions therefore require $n^{\Omega_d(k)}$ gates. At $m=\lceil 2k\log n\rceil$ this is tight up to a constant in the exponent for every fixed depth $d\ge3$ (\cref{sec:exact}).

\paragraph{Public-key encryption.} In the matrix example, the last column of $[A\mid Ax]$ is the XOR of the $k-1$ selected columns. Thus $[A\mid Ax]$ has exactly the planted distribution conditioned on $n\in S$. The distinguishing bound still holds under this conditioning (\cref{cor:pinned}). At security parameter $\lambda$, DVV's public key consists of $\lambda$ columns of $\lambda$ bits each, so we need the bound even at $m=n=\lambda$. Analyzing DVV's sparse sampler with $h=\lceil(\log\lambda)^2\rceil$ gives both their Assumption~5.12 for square matrices and the corresponding bound for the rectangular matrix used in encryption (\cref{cor:dvv}). Combining DVV's scheme with the last-coordinate encoding from their Construction~4.2 gives a perfectly correct variant with $\AC^0$ algorithms. For every fixed $d$, the variant with DVV's sparse sampler has IND-CPA advantage at most $2^{-\Omega(h)}$ against adversaries of depth at most $d$ and size at most $\lambda^{\eta_d h}$ for some $\eta_d>0$ (\cref{thm:pke}). Security is unconditional within the stated circuit model.

\paragraph{One distribution for all depths.}\label{par:independence} DVV's second open question~\cite[p.~40]{DVV} pairs the problem of public-key encryption in $\AC^0$ with a question about pseudorandomness. Can a single family of distributions with only polylogarithmic independence fool $\AC^0$ at every fixed depth? Take $m=n$ and $k=\lceil(\log n)^2\rceil$. Any $k-1$ bits lie in at most $k-1$ entries and hence are independent and uniform under $P$. A parity test on $k$ bits already detects a bias, but hiding the planted set makes the bias tiny. By \cref{thm:lists}, every polynomial-size circuit family of fixed depth $d$ has advantage at most $n^{-c_d k}$ for all sufficiently large $n$. Write $N=n^2$ for the number of input bits. For every fixed $\varepsilon>0$, $P$ is at statistical distance $1-o(1)$ from every distribution whose marginal on each set of at most $N^\varepsilon$ bits is uniform (\cref{cor:independence}).

\subsection{Technical Overview}\label{sec:overview}

\paragraph{Resampling one entry.}\label{par:resampling} Fix $S$ and draw $X\sim P_S$. Deleting any one planted entry leaves $n-1$ independent uniform entries, since each assignment to them has a unique completion to a zero sum. Replacing the deleted entry by a fresh uniform sample therefore restores $U$.
Draw $Y\sim U$ independently and give each $i\in S$ a selector bit $z_i$. Keep $X_i$ if $z_i=1$ and replace it by $Y_i$ if $z_i=0$. Let $f(z)$ be the output of $A$ on the resulting list. The all-ones setting keeps the sample from $P_S$. Every other setting replaces at least one entry and gives a sample from $U$. Writing $p_S$ and $p_U$ for the respective acceptance probabilities of $A$, we get
\[
   \E_{X,Y\mid S} \left[f(z)\right]=p_U+(p_S-p_U)\prod_{i\in S}z_i.
\]
The product is the AND of the selectors, equal to one exactly when we keep every planted entry.

\paragraph{Extracting the gap.}\label{par:gap} In the expected output above, $p_S-p_U$ is the coefficient of $\prod_{i\in S}z_i$. We can recover this gap by extracting that coefficient from $f$ for each draw of $X,Y$ and then averaging.

In a multilinear polynomial, each selector occurs at most once per monomial. Grouping terms by whether they contain $z_i$ gives $f=a+z_i b$, where $a,b$ depend only on the other selectors. Setting $z_i$ to $0$ and $1$ gives $f_0=a$ and $f_1=a+b$, respectively. Thus $f=f_0+z_i(f_1-f_0)$. For three selectors, start with $z_1$, so $f_0=f(0,z_2,z_3)$ and $f_1=f(1,z_2,z_3)$. Apply the same rule to each of these functions, now setting $z_2$ to zero and one while leaving $z_3$ free. We obtain
\[
   \begin{aligned}
      f_0 &= f(0,0,z_3)+z_2 b_0(z_3), &\qquad b_0(z_3)&=f(0,1,z_3)-f(0,0,z_3),\\
      f_1 &= f(1,0,z_3)+z_2 b_1(z_3), &\qquad b_1(z_3)&=f(1,1,z_3)-f(1,0,z_3).
   \end{aligned}
\]
Substitute these formulas for $f_0$ and $f_1$ into $f=f_0+z_1(f_1-f_0)$. For each fixed $z_3$, the coefficient of $z_1z_2$ is $g(z_3)=b_1(z_3)-b_0(z_3)$. Writing $g(z_3)=g(0)+z_3(g(1)-g(0))$ shows that the coefficient of $z_1z_2z_3$ is $g(1)-g(0)$.

Each step is forced, so applying this rule to all $k$ selectors gives the unique real multilinear polynomial for $f$. Each $f(z)$ of a $z \in \{0,1\}^k$ appears once in the coefficient of the full product. The difference in $z_i$ adds the part with $z_i=1$ and subtracts the part with $z_i=0$, so the sign of $f(z)$ flips once per zero in $z$. For example, $f(1,0,0)$ has a minus sign in $b_1(0)$, keeps that sign in $g(0)$ and has a plus sign in $g(1)-g(0)$. Writing $|z|$ for the number of ones, we obtain the coefficient of the full product as the \emph{discrete derivative}
\begin{equation}\label{eq:discrete-derivative}
   \partial_S f=\sum_{z\in\{0,1\}^S}(-1)^{k-|z|}f(z).
\end{equation}
Datta~\cite{Datta} used such a derivative on the edges of a hidden path.

\phantomsection\label{par:advantage}If $\deg f<k$, the product of all $k$ selectors is absent, so its coefficient $\partial_S f$ is zero. Only draws with $\deg f=k$ can therefore contribute to $\E[|\partial_S f|]$. On each such draw the derivative is a signed sum of $2^k$ bits, so its magnitude is at most $2^k$. Since $\E_{X,Y\mid S}[\partial_S f]=p_S-p_U$, averaging over $S$ gives
\[
   \Delta_A(P,U)=\bigl|\E[\partial_S f]\bigr|
   \le \E[|\partial_S f|]\le 2^k\Pr[\deg f=k].
\]

\paragraph{Low degree on the faces.}\label{par:faces} To bound $\Pr[\deg f=k]$, we would like to view $f$ as a \emph{random restriction} of a Boolean circuit. A natural first attempt is to give every position $j$ a selector $w_j$ choosing between $Y_j$ and $X_j$. A leaf of $A$ testing a predicate $h$ at position $j$ then outputs $h(Y_j)$ when $w_j=0$ and $h(X_j)$ when $w_j=1$. These two values determine whether the leaf outputs a constant, $w_j$ or its negation. Fixing all the pairs $(Y_j,X_j)$ therefore turns $A$ into a Boolean circuit on $n$ selectors. If we leave the selectors in $S$ free and fix the rest by independent fair coin flips, the resulting function has the same distribution as $f$, since either choice at each position outside $S$ gives an independent uniform entry.

H{\aa}stad's switching argument~\cite{Hastad} bounds the probability that a fixed circuit fails to simplify when we choose the free inputs uniformly at random. To apply this bound after fixing the pairs, we would need the free set $S$ to remain uniform. Before we fix the pairs, every $k$-subset $T$ of $[n]$ has probability $1/\binom nk$ of being $S$. Fixing the pairs also fixes $X$. If $\sum_{j\in T}X_j\ne0$, the planted equation rules out $S=T$, so the conditional probability of this event drops to zero. Even one such $T$ suffices to make the conditional distribution of $S$ nonuniform.

Think of the selector settings $z$ as the vertices of a cube. Fixing $z_i=0$ and letting the other selectors vary gives a \emph{face}. Everywhere on this face we use $Y_i$ in place of $X_i$. As we saw above, deleting $X_i$ leaves the other entries of $X$ independent and uniform for every $S$ containing $i$. We can therefore sample the circuit for this face before choosing the other $k-1$ planted positions. Fix $i\in[n]$ and condition only on $i\in S$. For each $j\ne i$, draw a pair $(V_j^0,V_j^1)$ uniformly from $G^2$, independently of $Y_i$, $S$ and the other pairs. Before choosing the free positions, form the Boolean circuit $B_i$ on $n-1$ selector bits $w_j$ given by
\[
   B_i(w)=A(W_1,\ldots,W_n),\qquad W_i=Y_i,\qquad W_j=V_j^{w_j}\quad(j\ne i).
\]
Every leaf testing position $i$ is now constant. At each other position $j$, the two values $h(V_j^0)$ and $h(V_j^1)$ again determine whether the leaf outputs a constant, $w_j$ or its negation.

Now apply a random restriction $\rho$ to $B_i$. Leave the bits indexed by $S\setminus\{i\}$ free and fix the others by independent fair coin flips. The free set is a uniform $(k-1)$-subset of $[n]\setminus\{i\}$ independent of $B_i$. At the free positions the pairs have the same joint distribution as $(Y_j,X_j)$ on the original face, and each position outside $S$ receives an independent uniform entry. Identifying the free bits $w_j$ with $z_j$, we see that $B_i|_\rho$ has the same distribution as $f|_{z_i=0}$. This equality in distribution holds jointly for the functions computed at all corresponding gates.

For $A$ as in \cref{thm:lists}, apply \cref{lem:boolean} to the fixed circuit $B_i$. With high probability over $\rho$, the function computed by each gate after restriction has a decision tree of height less than $t=\lfloor k/3\rfloor$. Each accepting path contributes the product of the literals along it. Summing these products gives a polynomial of degree at most $t$ in the free bits, hence the same degree bound for every gate of $A$ on the face $z_i=0$. If the failure probability conditional on $i\in S$ is at most $\varepsilon$ for each $i$, the probability of failure on any of the $k$ faces is at most $\sum_{i=1}^n\Pr[i\in S]\varepsilon=k\varepsilon$ by a union bound.

\paragraph{The missing corner.}\label{par:corner} The faces $z_i=0$ cover the whole cube except for the all-ones corner $\1$, where we keep every planted entry. If $f$ has degree at most $t$ on each of these faces, what can we say about $f(\1)$? Every monomial of $f$ other than the full product omits some selector $z_i$. Setting $z_i=0$ leaves that monomial and its coefficient unchanged. It therefore appears in the polynomial for $f$ on the face $z_i=0$, where every monomial has degree at most $t$. Thus
\[
   f(z)=q(z)+(\partial_S f)\prod_{i\in S}z_i,\qquad \deg q\le t.
\]
The values of $f$ on the faces determine $q$. Since $\partial_S f=f(\1)-q(\1)$, it remains to show that $q$ also agrees with $f$ at the missing corner.
The AND of all $k$ selectors shows why the face bounds on the output alone do not suffice. Label the selectors $z_1,\ldots,z_k$. The polynomial $f(z)=z_1\cdots z_k$ consists of the full product alone, so $q=0$ even though $f(\1)=1$. This AND has degree $k$ on the whole cube and vanishes on every face $z_i=0$.

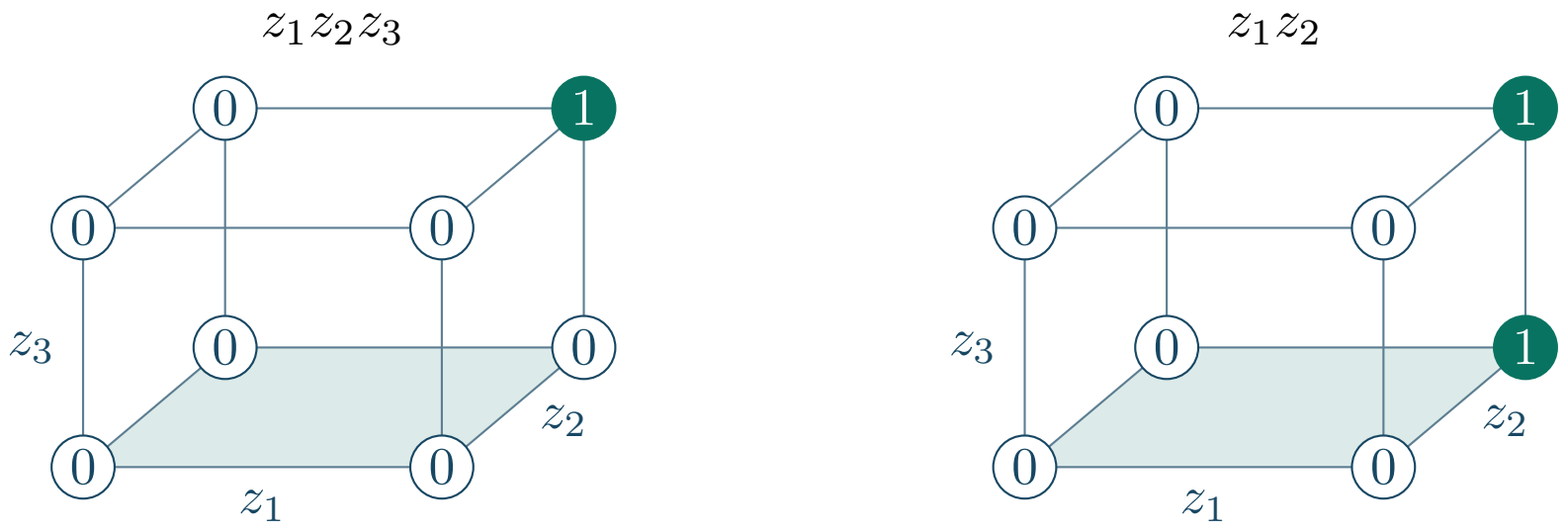
\begin{figure}[htb]
\centering
\begin{tikzpicture}[x=1cm,y=1cm,font=\small,zero/.style={circle,draw=ink,fill=white,text=ink,inner sep=0pt,minimum size=12pt},one/.style={zero,fill=accent,draw=accent,text=white}]
  \foreach \offset/\prefval/\exprname in {0/0/{z_1z_2z_3},6.3/1/{z_1z_2}}{
    \begin{scope}[xshift=\offset cm]
      \fill[accent!14] (0,0)--(2.4,0)--(3.35,.8)--(.95,.8)--cycle;
      \draw[ink!70] (0,0)--(2.4,0)--(3.35,.8)--(.95,.8)--cycle
        (0,1.6)--(2.4,1.6)--(3.35,2.4)--(.95,2.4)--cycle;
      \foreach \x/\y in {0/0,2.4/0,.95/.8,3.35/.8}{
        \draw[ink!70] (\x,\y)--++(0,1.6);
      }
      \foreach \x/\y in {0/0,2.4/0,.95/.8,0/1.6,2.4/1.6,.95/2.4}{
        \node[zero] at (\x,\y) {$0$};
      }
      \ifnum\prefval=1
        \node[one] at (3.35,.8) {$1$};
      \else
        \node[zero] at (3.35,.8) {$0$};
      \fi
      \node[one] at (3.35,2.4) {$1$};
      \node[left,text=ink] at (-.05,.8) {$z_3$};
      \node[below,text=ink] at (1.2,-.02) {$z_1$};
      \node[right,text=ink] at (2.92,.31) {$z_2$};
      \node at (1.67,2.93) {$\exprname$};
    \end{scope}
  }
\end{tikzpicture}
\caption{The selector cube for $k=3$, with the origin at the front left of the shaded face $z_3=0$. The AND on the left is zero on every face $z_i=0$. Its two-input prefix on the right has degree two on the shaded face.}
\label{fig:corner}
\end{figure}

Now fix $z_k=0$ and add the inputs to the AND one at a time. For every $1\le j<k$, the first $j$ selectors are still free on this face, so their product $z_1\cdots z_j$ has degree $j$. The degree first exceeds $t$ at $j=t+1<k$. Only when we include the last input $z_k$ does the product vanish. In \cref{fig:corner}, for instance, $z_1z_2$ has degree two on the shaded face $z_3=0$, exceeding $t=1$, while $z_1z_2z_3$ is identically zero there.

\phantomsection\label{par:prefixes}This suggests tracking the \emph{prefixes} of every gate. Fix an order on the $b$ inputs of a gate $g$. Its $j$th prefix applies the operation of $g$ to the first $j$ inputs, so the last prefix is $g$ itself. For each $1\le j<b$, we add a separate copy of $g$ wired directly to its first $j$ inputs. All the copies run in parallel with $g$, so the depth stays the same. To count the extra gates, write $R=\size(A)\le n^{c_d k}$. Before ordering the inputs at each gate, we remove duplicate wires and combine all leaves testing the same entry into one predicate. This leaves at most $R+n$ inputs per gate, so the circuit with all prefixes has at most $M=R(R+n+1)\le n^{3c_d k}$ gates. We now apply \cref{lem:boolean} to this enlarged circuit. Even after summing over the $k$ faces, the probability that some gate or prefix exceeds degree $t=\lfloor k/3\rfloor$ on one of them is at most $4kM n^{-k/(12d)}=n^{-\Omega_d(k)}$, since $3c_d<1/(12d)$.

Suppose these face bounds hold. The decomposition above applies to every prefix. On the whole cube, the only possible term of degree greater than $t$ is a multiple of $\prod_{i\in S}z_i$. Such a term changes the value of the prefix only at the missing corner $\1$. Where in the circuit could it first appear?

Although the circuit computes the prefixes of a gate in parallel, we can analyze them one input at a time. Visit the gates from the leaves up and examine the prefixes of each gate in order of increasing length. If the full product occurs, consider the first prefix in this order for which its coefficient is nonzero. Every earlier prefix then has degree at most $t$ on the whole cube. Each input to the current gate is either a leaf, of degree at most one, or the last prefix of an earlier gate. Thus every input also has degree at most $t$. Since the first prefix of the gate is just its first input, the full product must appear when we extend a shorter prefix by one input.

Let $u$ be the polynomial of that shorter prefix and $v$ the polynomial of the next input. Both have degree at most $t$. The extended prefix computes $uv$ for AND and $u+v-uv$ for OR. Each monomial in $uv$ uses at most $2t$ distinct selectors, and repeated factors reduce by $z_i^2=z_i$. The extended prefix therefore has degree at most $2t<k$, so it cannot contain the full product.
It follows that $\deg f\le t$ on the whole cube. In particular, $f(\1)=q(\1)$ and $\partial_S f=0$. In \cref{sec:general} we bound the failure probability under the sole assumption that resampling any one planted entry restores the original product distribution.

\subsection{Related work}\label{sec:related}

\paragraph{Fine-grained cryptography.} DVV~\cite{DVV} ask which cryptographic tasks are possible when the honest parties have fewer resources than the adversary. Earlier work considered running time~\cite{Merkle} and storage~\cite{CM}. An example for circuits is already implicit in H{\aa}stad's work~\cite{Hastad87}. As DVV~\cite[Appendix~A]{DVV} explain, an $\mathsf{NC}^0$ permutation can be one-way against $\AC^0$ because its inverse computes parity in one output bit.

DVV construct pseudorandom generators, weak pseudorandom functions, secret-key encryption and collision-resistant hash functions in $\AC^0$ with unconditional security against $\AC^0$. A key step is to show that $(A,Ax)$ looks like $(A,b)$ for a matrix $A$ with sparse rows and uniform $x,b$. Suppose the number $n$ of columns is a power of two and put $r=n/(\log n)^3$. With high probability, every set of fewer than $r$ rows of $A$ is linearly independent~\cite[Lemmas~2.9--2.11]{DVV}. Conditional on such an $A$, every set of fewer than $r$ bits of $Ax$ is uniformly distributed, so Braverman's theorem~\cite{Braverman} applies. DVV's public-key candidate uses a uniform matrix and a sparse secret. \Cref{cor:dvv} proves their indistinguishability assumption in this case.

Wang and Pan~\cite[Sec.~5, Theorem~6]{WPAC} give a noninteractive zero-knowledge proof system for $\AC^0$ circuit satisfiability with perfect soundness and unconditional zero knowledge against $\AC^0$. In a concurrent manuscript, Datta~\cite{Datta} obtains perfectly correct public-key encryption in $\AC^0$ with unconditional security against $\AC^0$. Datta hides the path of a point through a sequence of permutations whose product fixes it. We hide the set of columns whose XOR gives the last column.

For the larger adversary class $\mathsf{NC}^1$, DVV~\cite[Theorem~4.1]{DVV} obtain public-key encryption under the assumption $\mathsf{NC}^1\subsetneq\oplus\mathsf{L}/\mathrm{poly}$. The same separation underlies constructions of fully homomorphic encryption and verifiable computation~\cite{CG}, hash proof systems and trapdoor one-way functions~\cite{EWT}, noninteractive zero-knowledge proofs~\cite{BDK,WPNC} and attribute-based encryption~\cite{WPC}. Chen et al.~\cite{CCHSYZ} study the Fiat--Shamir transformation against $\AC^0[2]$ adversaries and prove soundness for certain protocols under a different worst-case assumption.

\paragraph{Bounded independence.} Braverman's theorem~\cite{Braverman}, as sharpened by Tal~\cite{Tal} and Harsha and Srinivasan~\cite{HS}, implies that every distribution with $(\log M)^{O(d)}\log(1/\varepsilon)$-wise independence fools circuits of size $M$ and depth $d$ to error $\varepsilon$.

Why does $k=\lceil(\log n)^2\rceil$ work at every depth in \hyperref[par:independence]{our example}? Fix a guess $T$ for the planted set. Both $P_T$ and $P$ are $(k-1)$-wise independent. Testing parity on the least significant bits in $T$ is in $\AC^0$ and gives advantage $1/2$ against $P_T$. Against $P$, only the event $S=T$ contributes, so the advantage falls to $1/(2\binom nk)=n^{-k+o(k)}$ (\cref{sec:parity}). \Cref{thm:lists} shows that hiding $S$ limits \emph{every} polynomial-size depth-$d$ test to advantage $n^{-\Omega_d(k)}$.

\paragraph{Planted subgraphs.} Rossman~\cite[Theorem~1.1]{Rossman} showed that for fixed $k\ge3$, planting a clique on a random $k$-set in $G(n,n^{-2/(k-1)})$ changes the output of a constant-depth circuit of size $O(n^{k/4})$ with probability $o(1)$. Amano~\cite{Amano} extended the method to other patterns, including hypercliques. Li, Razborov and Rossman~\cite{LRR} determined the average-case circuit-size exponent at the appearance threshold of any fixed pattern up to a factor of two. Rosenthal~\cite{Rosenthal} improved the average-case upper bound for the colored problem. We use the gate prefixes of Li, Razborov and Rossman to trace a monomial through the circuit as in Chukhin's hyperclique lower bound~\cite{Chukhin}.

Chen and Flum~\cite[Theorem~4.6]{CF} allow the clique size to grow with $n$. Taking $p=n^{-1/\log n}=1/2$ in their theorem shows that for every fixed $0<\xi<1$, planting a clique of size $k\le n^\xi$ in $G(n,p)$ changes the output of any $\AC^0$ circuit family with probability $o(1)$. Gamarnik, Mossel and Zadik~\cite{GMZ} used sharp thresholds to prove lower bounds for exact recovery in a dense planted-clique model.

A single edge already gives distinguishing advantage $\binom k2/(2\binom n2)$ in $G(n,1/2)$, since planting forces that edge whenever the clique contains both endpoints. For a planted zero sum, even a test reading $k-1$ entire entries has zero advantage.

\paragraph{Planted solutions and average-case complexity.} Agrawal, Saha, Schwartzbach, Vanukuri and Vasudevan~\cite{ASSVV} study planted $\kSUM$ and $\kXOR$ in the sparse regime, where a uniform list is unlikely to have a solution. They give conditional running-time lower bounds, reductions from search to decision and public-key encryption under hardness assumptions on $\kXOR$ and learning parity with noise. For $k$-Orthogonal Vectors ($\OV$), K\"uhnemann, Polak and Rosen~\cite{KPR} plant a solution so that any $k-1$ planted vectors retain their original product distribution. They use this property for search-to-decision reductions. We use it to apply a switching lemma after resampling one entry.

LaVigne, Lincoln and Vassilevska Williams~\cite{LLVW} base noninteractive key exchange on the hardness of planted Zero-$k$-Clique, where the edges of a hidden clique have weights summing to zero. Alman, Huang and Yeo~\cite{AHY} show that if one-way functions do not exist, the average-case $\kSUM$ and Zero-$k$-Clique conjectures fail for sufficiently large constant $k$. A separate line of work derives average-case hardness from worst-case hypotheses~\cite{BRSV,DLV}. In particular, Dalirrooyfard, Lincoln, Saha and Vassilevska Williams~\cite{DLSVW} obtain conditional time lower bounds for computing the parity of the number of $\kXOR$, $\kSUM$ or $\OV$ solutions on specific input distributions.

In the dense regime the usual goal is to find one of many solutions in a random list~\cite{Wagner,DKK}. Detecting a planting can then be hard even for unrestricted tests. Let $Z$ count solutions and put $B=\binom nk$. Each solution gives one possible planted set, so $P(X)/U(X)=Z(X)/\E_U Z$. Under $U$ the solution indicators are pairwise independent, since two distinct sets each have an entry outside the other. These facts~\cite[Lemmas~3.11 and~4.3 of the full version]{ASSVV} imply that for either group
\[
   \operatorname{TV}(P,U)=\frac12\E_U\left[\left|\frac{Z}{\E_U \left[Z\right]}-1\right|\right]
   \le \frac{\sqrt{\operatorname{Var}_U \left[Z\right]}}{2\E_U \left[Z\right]}
   =\frac12\sqrt{\frac{2^m-1}{B}}.
\]
Thus if $2^m\le B n^{-2c_d k}$, statistical distance alone implies \eqref{eq:goal}. At $m=\lceil 2k\log n\rceil$ it is at least $1-n^{-k}$.

\paragraph{Worst-case circuit lower bounds.} Kane and Williams~\cite{KW} prove lower bounds for orthogonal vectors in branching programs and formulas. For $k=2$ they also give subquadratic $\AC^0$ formulas that succeed with probability $1-o(1)$ on independent bits of any fixed bias in $(0,1)$. Choudhury and Sreenivasaiah~\cite{CS} prove lower bounds for disjunctions of bounded-width CNFs computing $\OV$. Combining his hyperclique bound with a reduction of Choudhury, Limaye, Sreenivasaiah and Srinivasan~\cite{CLSS}, Chukhin~\cite[Theorem~1.3]{Chukhin} obtains an $n^{k-\varepsilon}$ gate lower bound for $\OV$ in dimension $(\log n)^C$. This holds for every fixed $k\ge2$, depth $d$ and $\varepsilon>0$, with $C$ depending on $d,k,\varepsilon$.

Lin~\cite{Lin} proves lower bounds for $\OV$, $\kXOR$ and $\kSUM$ by projections from colored subgraph isomorphism, requiring odd $k$ for $\kXOR$. For growing $k=n^{o(1)}$ the exponent is linear in $k$ through depth three. At arbitrary fixed depth $d$, the projections can encode a clique with at most $k$ edges, hence $O(\sqrt k)$ vertices. Beame's clique bound~\cite{Beame} applies up to logarithmic clique size and gives an exponent of order $\min\{\sqrt k,\log n\}$. Chukhin's clique bound~\cite[Theorem~1.2]{Chukhin} gives an exponent of order $\sqrt k$ throughout this range. For $d\ge4$, Lin obtains a linear exponent assuming a version of the Li--Razborov--Rossman bound~\cite{LRR} uniform over growing patterns. For $\kXOR$ and $\kSUM$, using an exact circuit as a distinguisher gives the linear exponent unconditionally for both parities of $k$ (\cref{cor:exact}).

\section{Resampling one planted entry}\label{sec:general}

What did we use about the equation $\sum_{i\in S}X_i=0$? Once we delete any one of the $k$ planted entries, all $n-1$ remaining entries are independent and uniform. In particular, we can look at the other $k-1$ planted entries \emph{together with} every entry outside $S$ and still see a uniform list. We prove the same distinguishing bound whenever deletion restores the original product distribution on the remaining positions.

We now allow each position to have its own distribution. For each $i\in[n]$, let $Q_i$ be a distribution on a finite alphabet and put $Q=\bigotimes_{i=1}^n Q_i$. For each $S\in\binom{[n]}k$, let $P_S$ be a distribution on the same lists as $Q$. In \cref{sec:zero-sums}, $P_S$ was uniform over lists whose entries in $S$ sum to zero. To sample from $P$, we still choose $S$ uniformly from $\binom{[n]}k$ and then draw $X\sim P_S$. Our only assumption on the distributions $P_S$ is that for every $S$ and every $i\in S$,
\begin{equation}\label{eq:deletion}
    X\sim P_S \quad\Longrightarrow\quad (X_j)_{j\ne i}\sim\bigotimes_{j\ne i}Q_j.
\end{equation}
Equivalently, replacing $X_i$ by an independent sample from $Q_i$ restores $Q$.

\subsection{The parameter range and one public position}\label{sec:range}

We prove the bound simultaneously for all $k$ in an explicit range. In \cref{sec:crypto} this will let us condition on the weight of a sparse secret, apply the bound at each possible weight in the range and then average.

\begin{theorem}[Resampling one entry]\label{thm:general}
Fix an integer $d\ge1$ and put $c_d=1/(100d)$. Let $n$ be sufficiently large in terms of $d$ alone and let
\begin{equation}\label{eq:range}
    100d\le k\le n^{1/(7d)}.
\end{equation}
If \eqref{eq:deletion} holds, every circuit $A$ of depth at most $d$ whose leaves each test a single entry satisfies
\[
    \size(A)\le n^{c_d k} \quad\Longrightarrow\quad \Delta_A(P,Q)\le n^{-c_d k}.
\]
\end{theorem}

\begin{proof}[Proof of \cref{thm:lists}]
For either group $G$ in \cref{sec:zero-sums}, take each $Q_i$ uniform on $G$, so that $Q=U$. Fix $S$ and $i\in S$. Every assignment to the other $n-1$ entries has exactly one completion to a planted zero sum, given by $X_i=-\sum_{j\in S\setminus\{i\}}X_j$. Thus deleting $X_i$ from a uniform solution gives the uniform distribution on $G^{n-1}$, as required by \eqref{eq:deletion}. This argument works in every finite abelian group. Since every sequence with $k\to\infty$ and $k=n^{o(1)}$ eventually satisfies \eqref{eq:range}, the claim follows from \cref{thm:general}.
\end{proof}

In the matrix example from the introduction, the circuit knows that the last column belongs to the planted set. We prove the same bound in this setting.

\begin{corollary}[One public position]\label[corollary]{cor:pinned}
Let $P^\star$ be the distribution of $X$ when we choose $S$ uniformly among the $k$-sets containing index $n$ and then draw $X\sim P_S$. Under the hypotheses of \cref{thm:general}, every such $A$ of size at most $n^{c_d k}$ satisfies $\Delta_A(P^\star,Q)\le n^{-c_d k}$.
\end{corollary}

Why does this require a separate argument? A circuit may accept more often under $P_S$ than under $Q$ for some sets $S$ and less often for others. These differences may cancel when we average over all $S$, but need not cancel when we average only over sets containing $n$. The \hyperref[par:advantage]{bound in \cref*{sec:overview}} depends only on the probability that the discrete derivative is nonzero. Conditioning on $n\in S$ can increase this probability by at most a factor of $1/\Pr[n\in S]=n/k$.

\subsection{From distinguishing advantage to degree}

We use the \hyperref[par:resampling]{resampling argument} of \cref{sec:overview} with the product distribution $Q$. Choose $S$ uniformly from $\binom{[n]}k$, draw $X\sim P_S$ and independently draw $Y\sim Q$. For each $i\in S$, the selector $z_i$ tells us whether to keep $X_i$ or replace it by $Y_i$. Write
\[
  X(z)_i=
  \begin{cases}
    Y_i & \text{if } i\in S\text{ and }z_i=0,\\
    X_i & \text{otherwise},
  \end{cases}
  \qquad f(z)=A(X(z)).
\]
Fix $S$ and let $p_S$ and $p_Q$ be the acceptance probabilities of $A$ under $P_S$ and $Q$. We have $X(\1)=X$. For any other $z$, the first replacement restores $Q$ by \eqref{eq:deletion}, and each further replacement preserves $Q$ by independence. Thus
\[
  \E_{X,Y\mid S}[f(z)]=p_Q+(p_S-p_Q)\prod_{i\in S}z_i.
\]
For fixed $S$, each draw of $X,Y$ determines a single Boolean function $f$ on the entire cube $\{0,1\}^S$. Expanding $f$ \hyperref[par:gap]{one selector at a time}, as in \cref{sec:overview}, gives the unique real multilinear polynomial representing $f$. We write $\deg f$ for the degree of this polynomial.

The discrete derivative $\partial_S f$ in \eqref{eq:discrete-derivative} extracts the coefficient of $\prod_{i\in S}z_i$. Indeed, for a monomial missing $z_i$, the summands at settings differing only in $z_i$ cancel in pairs. The full product contributes just once, at $\1$, with positive sign. We can therefore read off its coefficient in the expected output above and use linearity of expectation to obtain
\begin{equation}\label{eq:derivative}
  p_S-p_Q=\sum_{z\in\{0,1\}^S}(-1)^{k-|z|}\E_{X,Y\mid S}[f(z)]
  =\E_{X,Y\mid S}[\partial_S f].
\end{equation}
The full product is the only multilinear monomial of degree $k$ in these $k$ selectors, so $\partial_S f\ne 0$ exactly when $\deg f=k$. Since each of the $2^k$ terms in \eqref{eq:discrete-derivative} has magnitude at most one, $|\partial_S f|\le 2^k$. Averaging \eqref{eq:derivative} over $S$ gives
\begin{equation}\label{eq:failure}
  \Delta_A(P,Q)=\bigl|\E[\partial_S f]\bigr|
  \le \E[|\partial_S f|]\le 2^k\Pr[\deg f=k].
\end{equation}
For $P^\star$ we average \eqref{eq:derivative} only over sets containing $n$, so
\begin{equation}\label{eq:failure-pinned}
  \Delta_A(P^\star,Q)\le 2^k\Pr[\deg f=k\mid n\in S]
  \le \frac{n}{k}\,2^k\Pr[\deg f=k].
\end{equation}

\subsection{Recovering the missing corner}\label{sec:corner}

By \eqref{eq:failure} and \eqref{eq:failure-pinned}, our goal is to show that $f$ rarely has degree $k$ on the whole cube. On each face $z_i=0$, we have already replaced $X_i$, so we can use \eqref{eq:deletion} to bound the degree there. If every gate has degree at most $t<k/2$ on every such face, can we rule out degree $k$ on the whole cube?

Consider a circuit consisting of a single AND of all $k$ selectors. Its output is zero on every face $z_i=0$, yet it computes the full product $\prod_{i\in S}z_i$, which has degree $k$. The only input on which it outputs one is the \hyperref[par:corner]{missing corner} $\1$.
Now examine the AND one input at a time. Take $k=3$ and $t=1$ as in \cref{fig:corner}. On the face $z_3=0$, the prefix $z_1z_2$ already has degree two, exceeding our bound. Adding the last input makes the output vanish on that face. The prefix thus reveals a degree increase that we miss if we look only at the completed gate.

We use gate prefixes as in Li, Razborov and Rossman~\cite[Definition~3.14]{LRR}. Order the inputs $g_1,\ldots,g_b$ of each gate $g$. Write $p_j$ for the prefix applying the operation of $g$ to the first $j$ inputs, so $p_b=g$. Take the empty prefix $p_0$ to be one for AND and zero for OR. We compute each nonempty prefix with a single gate wired directly to its $j$ inputs. This preserves the depth of the circuit. To analyze degree, we can still view $p_j$ as the result of combining $p_{j-1}$ with $g_j$.

We specialize Chukhin's monomial-tracing argument~\cite[Sec.~3.2 and Lemma~4.1]{Chukhin} to the selectors. The key is to find the first prefix whose degree exceeds $t$ on the whole cube. At that step both the preceding prefix and the new input still have degree at most $t$, so the degree can reach at most $2t<k$. A monomial witnessing the increase must therefore still be visible on some face $z_i=0$.

\begin{lemma}[Missing corner]\label[lemma]{lem:corner}
Let $1\le t<k/2$. Suppose each leaf depends on at most one selector in $S$. If every gate and every prefix has degree at most $t$ on each face $z_i=0$ for $i\in S$, then every gate and every prefix has degree at most $t$ on the whole cube.
\end{lemma}

\begin{proof}
Visit the gates from the leaves up, examining the prefixes of each gate in order of increasing length. Suppose some prefix has degree greater than $t$ on the whole cube, and let $p_j$ be the first such prefix in this order.

How much can the degree increase when we add the $j$th input? The empty prefix is constant, so $j\ge1$. Since $p_{j-1}$ comes before $p_j$, it has degree at most $t$ on the whole cube. The new input $g_j$ is either a leaf, of degree at most one, or the last prefix of a gate we have already visited. In either case $\deg g_j\le t$ as well. On the Boolean cube we have
\[
  p_j=
  \begin{cases}
    p_{j-1}g_j & \text{for AND},\\
    p_{j-1}+g_j-p_{j-1}g_j & \text{for OR}.
  \end{cases}
\]
The product $p_{j-1}g_j$ has degree at most $2t$, and reducing repeated factors by $z_i^2=z_i$ cannot increase the degree. Thus in either case $t<\deg p_j\le 2t<k$.

Now we choose a monomial $\prod_{\ell\in T}z_\ell$ of maximum degree with nonzero coefficient in the multilinear polynomial for $p_j$. By the previous argument, it uses exactly $|T|=\deg p_j<k$ of the $k$ selectors, so we can choose $i\in S\setminus T$. Setting $z_i=0$ deletes precisely the monomials containing $z_i$ and leaves all other coefficients unchanged. In particular, our monomial still occurs on the face $z_i=0$. Hence $p_j$ has degree at least $|T|>t$ on this face, contradicting the hypothesis that every prefix has degree at most $t$ on every such face. Thus every prefix has degree at most $t$ on the whole cube, and each gate is its last prefix.
\end{proof}

\subsection{Short decision trees on a random set of selectors}

On the face $z_i=0$, the \hyperref[par:faces]{construction in \cref*{sec:overview}} lets us sample the Boolean circuit before choosing which $k-1$ of the other $n-1$ selectors to leave free. We use H{\aa}stad's switching lemma~\cite{Hastad} to obtain a short decision tree for each gate under the same restriction. At each internal node, a decision tree queries one selector bit and follows the branch labeled by its value. The leaf gives the output. The height of the tree is the maximum number of queries on a path from the root to a leaf.

\begin{lemma}\label[lemma]{lem:boolean}
Fix $d\ge1$, take $k$ in the range \eqref{eq:range} and put $t=\lfloor k/3\rfloor$. Let $B$ be a circuit of depth at most $d$ with $M$ gates on $n-1$ Boolean variables, with literals and constants at the leaves. A random restriction $\rho$ leaves a uniform $(k-1)$-subset of the variables free and fixes the others by independent fair coin flips. For all sufficiently large $n$ depending only on $d$, except with probability at most $4M n^{-k/(12d)}$, every gate of $B|_\rho$ has a decision tree of height less than $t$.
\end{lemma}

\begin{proof}
We use the form of the switching lemma that leaves a prescribed number of variables free~\cite[Corollary~1.1, with $m=1$]{IMP}. Let $F$ be a DNF of width at most $t$ on $N$ variables. For $p\le 1/13$, leave a uniform set of $pN$ variables free and fix the rest by independent fair coin flips. The restricted $F$ then has a decision tree of height less than $t$ except with probability at most $(13pt)^t$, regardless of the number of terms.

We simplify one level of the circuit at a time, keeping a fraction $1/q$ of the remaining variables free at each of $d$ stages, where $q=\lceil n^{1/(2d)}\rceil$. To finish with exactly $k-1$ free variables, we first leave a uniform set of $(k-1)q^d$ variables free. This is possible since
\[
  (k-1)q^d\le 2^d n^{1/2+1/(7d)}\le n-1
\]
for sufficiently large $n$. At stage $j=1,\ldots,d$, we choose the next free set uniformly among the $(k-1)q^{d-j}$-subsets of the current one. We make all these choices independently of the fair coin flips used to fix the variables, including those fixed before the first stage. By symmetry the final free set is uniform, and even conditional on this set the fixed values are independent fair bits. Thus the resulting restriction has exactly the law of $\rho$.
Call stage $j$ successful if every gate at depth $j$ has a decision tree of height less than $t$ after that stage. Fix the restrictions up to the start of stage $j$ and suppose all earlier stages succeeded. Every input to a gate $g$ at depth $j$ now has a tree of height less than $t$. For circuit leaves, this follows from $t>1$, since a constant needs no queries and a literal needs just one query to its variable. A gate at smaller depth already had such a tree at its own stage, and fixing more variables only prunes the tree.

If $g$ is an OR gate, it accepts if some input tree follows an accepting path. Each such path gives a conjunction of fewer than $t$ literals specifying its answers. Taking the disjunction over these paths gives a DNF of width less than $t$ for $g$. If $g$ is an AND gate, it rejects if some input tree follows a rejecting path, so the same construction gives a DNF for its complement. We can then flip the outputs of the tree for the complement. Stage $j$ reduces the number of free variables from $(k-1)q^{d-j+1}$ to $(k-1)q^{d-j}$, so the fraction retained is at most $p=1/q\le 1/13$ for sufficiently large $n$. By \eqref{eq:range} and our choices of $t$ and $q$,
\[
  \frac{13t}{q}\le \frac{13}{3}n^{-1/(2d)+1/(7d)}\le n^{-1/(3d)}.
\]
The switching lemma~\cite[Corollary~1.1]{IMP} therefore bounds the conditional probability that $g$ has no tree of height less than $t$ after stage $j$ by
\[
  (13t/q)^t\le n^{-t/(3d)}\le n^{-k/(12d)},
\]
where the last inequality uses $t=\lfloor k/3\rfloor\ge k/4$.

For each gate $g$ at depth $j$, let $E_g$ be the event that all earlier stages succeed but $g$ has no such tree after stage $j$. The bound above holds for every choice of earlier restrictions on which those stages succeed, so averaging gives $\Pr[E_g]\le n^{-k/(12d)}$. If any stage fails, $E_g$ occurs for some gate $g$ at the first stage to fail. A union bound over the $M$ gates gives a total failure probability of at most $M n^{-k/(12d)}$, which is stronger than claimed.
\end{proof}

\subsection{Applying the restriction bound on each face}

\begin{proof}[Proof of \cref{thm:general,cor:pinned}]
Set $t=\lfloor k/3\rfloor$ and let $R=\size(A)\le n^{c_d k}$. If the output is a leaf, its distribution is the same under every $P_S$ and $Q$ by \eqref{eq:deletion}, since $k\ge2$. Otherwise we first add the prefixes needed for \cref{lem:corner}.

\emph{Counting prefixes.} A gate may have arbitrarily many leaves testing the same entry. Combine them into a single predicate of that entry by taking their conjunction or disjunction according to the gate. Remove duplicate wires from other gates. Each gate now has at most $n$ inputs from leaves and at most $R$ from gates. Fix the input orders before drawing $S,X,Y$ and add all nonempty proper prefixes in parallel with their gates. The enlarged circuit has depth at most $d$ and at most
\[
    M=R(R+n+1)\le 3n^{2c_d k}\le n^{3c_d k}
\]
gates, since $c_d k\ge1$. In particular, the alphabet sizes do not enter the bound.

\emph{Sampling the circuit before the free set.} Fix $i\in[n]$ and condition on $i\in S$. Everywhere on the face $z_i=0$ we use $Y_i$ in place of $X_i$. By \eqref{eq:deletion}, the joint distribution of $Y_i$ and the pairs $(Y_j,X_j)$ for $j\ne i$ is the same for every $S$ containing $i$. Thus even after we reveal all these samples, $S\setminus\{i\}$ remains a uniform $(k-1)$-subset of $[n]\setminus\{i\}$.

Draw $Y_i\sim Q_i$ and, for each $j\ne i$, draw $V_j^0,V_j^1\sim Q_j$, all independently. Feed the enlarged circuit the list $W$ given by
\[
    W_i=Y_i,\qquad W_j=V_j^{w_j}\quad(j\ne i).
\]
Call the resulting Boolean circuit $B_i$. Once we fix these samples, a predicate $h$ at position $j\ne i$ has just two possible values $h(V_j^0),h(V_j^1)$. It therefore becomes a constant or a literal in $w_j$. All leaves at position $i$ are constant.
Now choose $S\setminus\{i\}$ uniformly among the $(k-1)$-subsets of $[n]\setminus\{i\}$. Leave those selectors free and fix the rest by independent fair coin flips, giving a restriction $\rho$ independent of $B_i$. At the free positions the pairs $(V_j^0,V_j^1)$ have the joint distribution of $(Y_j,X_j)$ on the face. Outside $S$ the selected entries are independent samples from their respective $Q_j$, just like the $X_j$ used there. Each pair is sampled once and used throughout the face. Identify $w_j$ with $z_j$ at the free positions. Then $B_i|_\rho$ and $f|_{z_i=0}$ have the same distribution as functions on the entire face. This equality in distribution holds jointly for all gates and prefixes.

\emph{From one face to the whole cube.} The product of the literals along a path in a decision tree is the indicator that the input follows that path. Since each input follows exactly one path, summing these products over the accepting paths gives the output of the tree. If the tree has height less than $t$, each product has fewer than $t$ factors, so the output has degree less than $t$.

Let $E_i$ be the event that $i\in S$ and some gate or prefix has degree greater than $t$ on $z_i=0$. Applying \cref{lem:boolean} to each fixed $B_i$ and averaging gives $\Pr[E_i\mid i\in S]\le 4M n^{-k/(12d)}$. We need only this separate estimate for each face. The faces may be dependent in the original experiment.
If none of the $E_i$ occurs, every gate of $A$ and every prefix we added has degree at most $t$ on all $k$ faces. Each leaf depends on at most one selector, so \cref{lem:corner} gives $\deg f\le t$ on the whole cube. Taking a union bound and using $\Pr[i\in S]=k/n$ gives
\begin{equation}\label{eq:bad}
  \Pr[\deg f=k]\le\sum_{i=1}^n\Pr[i\in S]\Pr[E_i\mid i\in S]
  \le 4kM n^{-k/(12d)}.
\end{equation}
Substituting \eqref{eq:bad} into \eqref{eq:failure} and \eqref{eq:failure-pinned} gives
\[
  \Delta_A(P,Q)\le 4k\,2^k M n^{-k/(12d)},\qquad
  \Delta_A(P^\star,Q)\le 4n\,2^k M n^{-k/(12d)}.
\]
It suffices to bound the larger expression. For $n\ge 2^{50d}$ and $k\ge100d$ we have
\[
  4n\le n^2\le n^{k/(50d)},\qquad 2^k\le n^{k/(50d)}.
\]
Consequently, both advantages are at most $n^{(1/25+3/100-1/12)k/d}\le n^{-c_d k}$. All the estimates hold uniformly over \eqref{eq:range}.
\end{proof}

\section{Worst-case complexity and tightness}\label{sec:exact}

How large a circuit is needed for constant distinguishing advantage? One way to distinguish $P$ from $U$ is to decide whether a solution exists. This works well when $m$ is large enough that a uniform list is unlikely to have a solution. At the other extreme, if we can afford to test just one candidate set, how much advantage do we get?

\subsection{Exact decision and constant advantage}

\begin{corollary}[Exact decision]\label[corollary]{cor:exact}
Fix $d\ge1$. Let $n$ be sufficiently large in terms of $d$, let $k$ satisfy \eqref{eq:range} and suppose
\[
  m\ge m_0:=\left\lceil\log\binom nk\right\rceil+1.
\]
Every circuit of depth at most $d$ computing $\kXOR_{n,m,k}$ or $\kSUM_{n,m,k}$ on all lists has size greater than $n^{c_d k}$.
\end{corollary}

\begin{proof}
Let $A$ be such a circuit. It accepts every planted list. Under $U$, fix a set $T$ of $k$ positions and reveal all but one of its entries. Exactly one value of the last entry makes the sum zero, so $T$ is a solution with probability $2^{-m}$. Taking a union bound over $T$ gives
\[
  \Delta_A(P,U)=1-\Pr_{X\sim U}[A(X)=1]\ge 1-\binom nk 2^{-m}\ge 1/2.
\]
By \cref{thm:general}, a circuit of size at most $n^{c_d k}$ has advantage at most $n^{-c_d k}<1/2$.
\end{proof}
Here $m_0=\Theta(k\log(n/k))$. At $m=\lceil 2k\log n\rceil$ the same calculation gives advantage at least $1-n^{-k}$. The width assumption enters only in passing to exact decision. The distinguishing bound holds at every width, although when $2^m\le\binom nk n^{-2c_d k}$ the statistical distance estimate in \cref{sec:related} already gives this bound for unrestricted tests.

For growing $k=n^{o(1)}$, $m_0\le m=O(k\log n)$ and fixed $d\ge3$, both exact decision and distinguishing with advantage at least $1/3$ require size $n^{\Theta_d(k)}$. For the upper bounds, the depth-three circuits of Lin~\cite[Appendix~E]{Lin} test each candidate set by a CNF on ordinary input bits and take the OR over all $\binom nk$ sets. With $b=\lceil\log k\rceil$ and $t=\lceil m/b\rceil$, the circuit sizes are at most
\[
  1+\binom nk\bigl(1+m2^{k-1}\bigr) \quad\text{for }\kXOR,\qquad
  1+\binom nk\bigl(1+t2^{k\min\{m,2b\}}\bigr) \quad\text{for }\kSUM.
\]
Both bounds are $n^{k+o(k)}$ since $\binom nk=n^{k-o(k)}$, $b=o(\log n)$ and $t\le m=O(k\log n)$. Each circuit decides the problem exactly and hence distinguishes $P$ from $U$ with advantage at least $1/2$.


\subsection{Advantage at polynomial size and bounded independence}\label{sec:parity}

Return to the parity test from the introduction. We do not know $S$, so fix a guess $T\in\binom{[n]}k$ in advance. Let $A_T$ accept if the least significant bits of the entries in $T$ have even parity. For $\kXOR$ this checks one bit of the planted equation. For $\kSUM$ it checks the equation modulo two, so no carry is involved.

When $S=T$ the test always accepts. When $S\ne T$, choose $i\in S\setminus T$. Deleting $X_i$ leaves all entries of $T$ independent and uniform, so the test accepts with probability $1/2$, just as under $U$. The only contribution to the advantage comes from guessing the entire set correctly. Hence for every $m\ge1$,
\[
  \Delta_{A_T}(P,U)=\tfrac12\Pr[S=T]=\frac{1}{2\binom nk}.
\]

This calculation also determines the exact degree of independence of the input bits. Any $k-1$ bits lie in at most $k-1$ entries, so for every $S$ we can delete a planted entry without touching those bits. They are therefore independent and uniform under $P_S$ and hence under $P$. The $k$ bits read by $A_T$, however, have even parity with probability strictly greater than $1/2$ under $P$. Thus $P$ is exactly $(k-1)$-wise independent.

For growing $k\le(\log n)^B$ with fixed $B$, this test has polynomial size and constant depth. Divide the $k$ bits into blocks of at most $\lfloor\log n\rfloor$ bits. Compute each block parity by a truth table of size $O(n)$ and repeat on the resulting parities. After $O_B(1)$ rounds only one bit remains. Thus a polynomial-size $\AC^0$ family achieves advantage $n^{-k+o(k)}$ in this range, matching the exponent in \cref{thm:lists} up to a constant factor.

Together with \cref{thm:lists}, the parity test answers DVV's question about bounded independence~\cite[p.~40]{DVV}. The small bias on a fixed set of $k$ bits leaves open how close $P$ could be to a distribution with much more independence. To rule out even a close approximation, we look for a zero sum on \emph{any} set of $k$ positions, using only a few bits per entry.

\begin{corollary}[One distribution for all depths]\label[corollary]{cor:independence}
For each sufficiently large $N$, put $n=\lfloor\sqrt N\rfloor$, $m=n$ and $k=\lceil(\log n)^2\rceil$. For either $\kXOR$ or $\kSUM$, let $D_N$ be the distribution obtained by appending $N-n^2$ independent uniform bits to a sample from $P$. Then $D_N$ is exactly $(k-1)$-wise independent. Every polynomial-size circuit family of fixed depth $d$ has advantage at most $n^{-c_d k}$ in distinguishing $D_N$ from uniform for all sufficiently large $N$. For every fixed $\varepsilon>0$ and all sufficiently large $N$, $D_N$ has statistical distance at least $1-n^{-k}$ from every distribution on $N$ bits whose marginal on each set of at most $N^\varepsilon$ bits is uniform.
\end{corollary}

\begin{proof}
Independent padding preserves both the uniformity of every $k-1$ bits and the bias witnessed by $A_T$. Since $N<(n+1)^2$ and $k\to\infty$, any polynomial in $N$ is eventually at most $n^{c_d k}$. Fixing the padding, applying \cref{thm:lists} and averaging over the padding gives the advantage bound.

Keep the $b=\lceil 2k\log n\rceil$ least significant bits of each entry. Under $D_N$ the planted set still sums to zero, since truncation preserves XOR and reduces a modular sum modulo $2^b$. For a fixed $k$-set, the truncated sum depends on just $kb=O((\log N)^5)$ bits. Under any distribution $Q$ with $kb$-wise independent uniform bits, this sum is uniform, so
\[
   \Pr_Q[\text{some $k$-set has truncated sum zero}]\le\binom nk 2^{-b}\le n^{-k}.
\]
The same event has probability one under $D_N$. This proves the distance bound since $kb\le\lfloor N^\varepsilon\rfloor$ for all sufficiently large $N$.
\end{proof}

\section{Sparse secrets and public-key encryption}\label{sec:crypto}

The public key and the ciphertext in DVV's scheme~\cite[Sec.~5.5, Construction~5.5]{DVV} give us two instances of the same question. Can a circuit tell the XOR of a few randomly selected columns from a fresh uniform column? What if we give it the XOR of a few rows instead? In both cases the circuit sees the matrix as well.

The receiver secretly selects a few columns of a uniform binary matrix, appends their XOR as the last column and publishes the resulting matrix. In every row, the last bit now equals the parity of the bits at the secret positions. To encrypt zero, the sender takes the XOR of a few randomly chosen rows. This preserves the parity relation even though the sender does not know the secret positions. To encrypt one, DVV use an independent uniform row. The receiver outputs zero exactly when the parity check passes. An encryption of zero always passes, while a uniform row passes with probability $1/2$. We remove this one-sided error using DVV's last-coordinate encoding~\cite[Construction~4.2]{DVV}. In our variant, the sender encrypts one by flipping the last bit of an encryption of zero, so the check always fails.
DVV's sparse-secret assumption~\cite[Assumption~5.12]{DVV} concerns the column question for a uniform square matrix. We use \cref{cor:pinned} to prove it and the corresponding bound for the rectangular matrix used to generate the key. Once we have replaced the public key by a uniform matrix, we can apply the same result to its rows.

We work over $\F_2$. All circuits in this section, including the honest algorithms and both stages of the adversary, use ordinary bit inputs. Write $\lambda$ for the security parameter and put $h=\lceil(\log\lambda)^2\rceil$. We take $\lambda$ large enough that $h\le\lambda-2$.

\subsection{The sparse-secret assumption}

Suppose $A$ has $q$ independent uniform columns of length $\lambda$. If the secret $x\in\F_2^q$ has weight $w$, appending $Ax$ gives $w+1$ columns whose XOR is zero. The circuit knows that the last column is one of them. For a uniform secret of fixed weight $w$, the argument of \cref{cor:independence} still gives exactly $w$-wise independence of the bits of $[A\mid Ax]$. Any $w$ bits miss a planted column, and the parity test on $w+1$ bits has positive advantage whenever the guessed set includes the last column.

DVV's sparse row sampler $\mathsf{SRSamp}(q,h)$~\cite[Construction~2.1]{DVV} selects at most $h$ positions in $[q]$ and returns their indicator vector. Its weight varies, and it can even return the zero vector. In that case $Ax=0$, whereas for every fixed nonzero $x$ the column $Ax$ is uniform. Thus each bit of $Ax$ has a slight bias toward zero. We first prove a distinguishing bound for fixed weights, then average over the sampler's choice of weight.

\begin{corollary}[Sparse secrets]\label[corollary]{cor:dvv}
Let $q\in\{\lambda-1,\lambda\}$. Draw $A\in\F_2^{\lambda\times q}$ and $b\in\F_2^\lambda$ independently and uniformly, and draw $x\in\F_2^q$ independently of both. Fix $d\ge1$ and put $\gamma_d=c_d/8$. For all sufficiently large $\lambda$, every circuit $D$ of depth at most $d$ and size at most $\lambda^{\gamma_d h}$ satisfies
\[
  \Delta_D\bigl((A,Ax),(A,b)\bigr)\le
  \begin{cases}
    \lambda^{-\gamma_d h} & \text{if $x$ is uniform of weight $w$ with $h/4\le w\le h$,}\\
    2^{-\Omega(h)} & \text{if $x$ is drawn by DVV's $\mathsf{SRSamp}(q,h)$.}
  \end{cases}
\]
The second bound for $q=\lambda$ proves Assumption~5.12 of~\cite{DVV}.
\end{corollary}

\begin{proof}
\emph{A uniform secret of weight $w$.} We allow $q=\lambda-2$ as well to cover an indexing convention in the sampler below. Take $n=q+1$, $m=\lambda$ and $k=w+1$. The set
\[
  S=\{j\in[q]:x_j=1\}\cup\{q+1\}
\]
is uniform among the $k$-sets containing the last position. Given $S$, the first $q$ columns of $[A\mid Ax]$ remain independent and uniform. The last column is the unique choice making the XOR on $S$ zero. Thus $[A\mid Ax]$ has distribution $P^\star$ and $[A\mid b]$ has distribution $U$.

Since $h/4\le w\le h$ and $h=\lceil(\log\lambda)^2\rceil$, we have $k=w+1=\Theta((\log\lambda)^2)$. As $\lambda-1\le n\le\lambda+1$, this puts $k$ in the range $100d\le k\le n^{1/(7d)}$ of \eqref{eq:range} for fixed $d$ and large $\lambda$. Also $k\ge h/4$ and $\log n\ge(\log\lambda)/2$, so $c_d k\log n\ge\gamma_d h\log\lambda$. The size and advantage bounds follow from \cref{cor:pinned}.

\emph{Which positions does the sampler select?} DVV's uniformity lemma~\cite[Lemma~2.6]{DVV} assumes a power-of-two length. We need both $\lambda-1$ and $\lambda$, so we analyze the sampler directly. Put $M=2^{\lceil\log q\rceil}$. The sampler~\cite[Construction~2.1]{DVV} draws $h$ independent batches of $h$ independent uniform addresses from $\{0,\ldots,M-1\}$. It uses the first batch with distinct addresses or returns the zero vector if all batches fail. A collision in one batch has probability at most $\binom h2/M$ by a union bound, so all batches fail with probability at most $(\binom h2/M)^h$.
The sampler sets $x_i=1$ exactly when the selected batch contains the address of position $i\in[q]$. DVV use $i-1$ on page~13 and $i$ in step~5 of Construction~2.1~\cite{DVV}. Only addresses corresponding to output positions are \emph{valid}. When $M>q$, the sampler ignores the $M-q$ extra addresses. When $M=q$ under the second convention, address zero is unused and address $q$ is unavailable, so $x_q=0$.

Conditional on success, the selected batch gives a uniform $h$-subset of the $M$ addresses, since earlier failures are independent of its contents. Given that exactly $w$ addresses are valid, symmetry makes the support of $x$ a uniform $w$-subset of the available positions. These are all of $[q]$ except in the case just described, where they are $[q-1]$. In that case we apply the fixed-weight bound to the first $q-1$ columns of $A$, fixing the independent unused column in $D$ and averaging over it afterwards.

\emph{How small can the weight be?} The fraction $p$ of valid addresses is $q/M>1/2$ or, in the exceptional case, $(M-1)/M\ge1/2$. In one batch each of the $h$ independent draws is valid with probability $p$, so the number $Z$ of valid draws is binomial with mean $hp\ge h/2$. A Chernoff bound gives $\Pr[Z<h/4]\le e^{-h/16}$. The addresses are distinct with probability at least $1-\binom h2/M\ge1/2$ for large $\lambda$. Conditioning on distinctness thus costs at most a factor of two, and then $Z$ equals the weight. Averaging the first bound over $h/4\le w\le h$ and allowing advantage one on all other outcomes gives
\[
  \Delta_D\bigl((A,Ax),(A,b)\bigr)
  \le \lambda^{-\gamma_d h}+\left(\binom h2/M\right)^h+2e^{-h/16}
  =2^{-\Omega(h)}.\qedhere
\]
\end{proof}

\subsection{A perfectly correct variant}

Choose a uniform $A\in\F_2^{\lambda\times(\lambda-1)}$ and an independent sparse column $x$ of length $\lambda-1$. Give the sender the public key $K$ and the receiver the secret key $s$, where
\begin{equation}\label{eq:keys}
  K=[A\mid Ax],\qquad s=\begin{pmatrix}x\\1\end{pmatrix}.
\end{equation}
For now, draw $x$ once from $\mathsf{SRSamp}(\lambda-1,h)$. For each encryption draw a fresh column $t$ from $\mathsf{SRSamp}(\lambda,h)$ independently of the key. The ones in $x$ select the columns of $A$ to XOR in $Ax$, and the ones in $t$ select the rows of $K$ to XOR in $t^\top K$. To decrypt a row $c$, compute $cs$ on all $\lambda$ coordinates. Appending a one to $x$ gives $s$ weight at most $h+1$. Since $Ks=Ax+Ax=0$, every XOR of rows of $K$ decrypts to zero. DVV~\cite[Construction~5.5]{DVV} encrypt zero by $t^\top K$ and one by an independent uniform row $u$. The bit $us$ is fair because $s_\lambda=1$. DVV observe that repetition reduces this one-sided error.

The same fact that makes $us$ fair lets us remove the error entirely. Flipping the last bit of \emph{any} ciphertext flips its decryption. We combine DVV's last-coordinate encoding~\cite[Construction~4.2]{DVV} with the sparse choice of rows. To encrypt $\mu\in\F_2$, let $e_\lambda$ be the last unit column and send
\begin{equation}\label{eq:shifted-encryption}
  c=t^\top K+\mu e_\lambda^\top.
\end{equation}
Here $Ks=0$ and $e_\lambda^\top s$ picks out the last bit of $s$. Thus for every choice of the key and encryption coins,
\[
  cs=t^\top(Ks)+\mu(e_\lambda^\top s)
    =t^\top(Ax+Ax)+\mu s_\lambda
    =0+\mu\cdot 1=\mu.
\]
It remains to show that $t^\top K$ looks uniform even to a circuit that sees $K$. Then adding the message to its last bit will hide the message.

\paragraph{Sampling exactly $h$ positions.}\label{par:fixed-weight} The second bound in \cref{cor:dvv} is weaker because too few addresses may be valid. To use the first bound at $w=h$, we give a sampler that always outputs weight $h$ and whose distribution is within statistical distance $2^{-q}$ of uniform at that weight.

On length $q\in\{\lambda-1,\lambda\}$, generate $q$ independent batches, each with $h$ slots. In each slot draw $q$ independent uniform $\lceil\log q\rceil$-bit integers and retain the first one in $\{0,\ldots,q-1\}$. Reject a batch if any slot is empty or two retained integers coincide. Use the first successful batch, adding one to each retained integer to obtain a position in $[q]$. If all batches fail, use the fixed support $[h]$. Each draw is valid with probability $p=q/2^{\lceil\log q\rceil}\ge1/2$. A slot stays empty exactly when all $q$ independent draws are invalid, which has probability $(1-p)^q\le 2^{-q}$. Given that all slots are filled, their values are independent and uniform in $\{0,\ldots,q-1\}$, so each pair coincides with probability $1/q$. A union bound over slots and pairs gives failure probability at most $h2^{-q}+\binom h2/q<1/2$ for large $\lambda$, since $h=O((\log q)^2)$. By symmetry the first successful batch gives a uniform $h$-subset. Only the fallback to $[h]$ can bias the output, and all $q$ independent batches fail with probability at most $2^{-q}$.

\subsection{Efficiency and security}

We use the following two-stage IND-CPA game. Given $K$, the first stage of the adversary outputs two bits $\mu_0,\mu_1$ and a state. The challenger chooses an independent fair bit $\beta$ and encrypts $\mu_\beta$. Given the state and the ciphertext, the second stage outputs a guess $\widehat\beta$. The advantage is $|\Pr[\widehat\beta=\beta]-1/2|$.

\begin{theorem}[Public-key encryption]\label{thm:pke}
The scheme in \eqref{eq:shifted-encryption} has perfect correctness and polynomial-size nonuniform $\AC^0$ algorithms. For every fixed $d\ge1$ there is an $\eta_d>0$ such that, for all sufficiently large $\lambda$, every randomized two-stage IND-CPA adversary with each stage of depth at most $d$ and size at most $\lambda^{\eta_d h}$ has advantage at most
\[
  \begin{cases}
    2^{-\Omega(h)} & \text{with DVV's sampler for $x$ and $t$,}\\
    \lambda^{-\eta_d h} & \text{with the fixed-weight sampler for $x$ and $t$.}
  \end{cases}
\]
Both security bounds also hold for DVV's original encryption rule with its one-sided error.
\end{theorem}

\begin{proof}
We proved correctness directly from \eqref{eq:shifted-encryption}. The security proof will also use the sender's circuit for forming a sparse combination of rows.

\emph{Sampling and inner products.} Both samplers use a constant number of rounds of selecting the first successful candidate. In each round, test all candidates in parallel and select a candidate if it passes and every earlier candidate fails. Comparisons, collision tests and the final membership tests all have polynomial size and constant depth.

In $Ax$ and $t^\top K$, the vectors $x$ and $t$ each have weight at most $h$. In decryption, the last bit of $s$ raises the weight bound to $h+1$. Padding $x$ and each row of $A$ with a trailing zero makes all inner products have length $\lambda$. We can therefore apply DVV's sparse inner-product lemma~\cite[Lemma~2.5]{DVV} with threshold $h+1=O((\log\lambda)^2)$ and compute the entries of each matrix product in parallel. This gives polynomial-size $\AC^0$ circuits for the honest parties.

\emph{Hiding the row combination.} To apply \cref{cor:dvv} to $K^\top$ with secret $t$, we would need $K^\top$ to be uniform. By \eqref{eq:keys}, $Ks=Ax+Ax=0$ and $s_\lambda=1$. Thus $s^\top K^\top=0$ with $s\ne0$, so $K^\top$ is always singular. We first replace $K$ by an independent uniform $\lambda\times\lambda$ matrix $R$. With $u$ an independent uniform row, compare
\begin{equation}\label{eq:row-hybrids}
  (K,t^\top K),\qquad (R,t^\top R),\qquad (R,u),\qquad (K,u).
\end{equation}
For the first comparison, fix $t$ and give the circuit $(L,t^\top L)$. It now compares $L=[A\mid Ax]$ with $L=R$, the rectangular case $q=\lambda-1$ of \cref{cor:dvv}. The last comparison restores the public key by the same argument with $(L,u)$ for fixed $u$. We average over the fixed choices of $t$ or $u$.
For the middle comparison, transpose both components. Since $(t^\top R)^\top=R^\top t$, the pairs become $(B,Bt)$ and $(B,u^\top)$ with $B=R^\top$. Transposition merely permutes bits, so $B$ is uniform and the circuit needs no extra gates. Now $B$ has $\lambda$ columns, and the square case $q=\lambda$ of \cref{cor:dvv} lets us replace the row combination by a uniform row.

To use \cref{cor:dvv} at $w=h$, replace the output of the \hyperref[par:fixed-weight]{fixed-weight sampler} by a uniform vector of weight $h$. This changes the acceptance probability by at most $2^{-q}$, the bound on the probability that all $q$ batches fail. We replace $x$ in the first and last comparisons and $t$ in the middle one.

\emph{Chosen messages.} Given $(L,v)$ from \eqref{eq:row-hybrids}, run the first stage on $L$, choose a fair bit $\beta$ and give the second stage its state and the challenge $v+\mu_\beta e_\lambda^\top$. Accept if $\widehat\beta=\beta$. The first pair gives the real game by \eqref{eq:shifted-encryption}. For the last pair, fix $K$ and the first stage's coins, hence the state and both messages. The challenge is $u$ if $\mu_\beta=0$ and $u$ with its last bit flipped otherwise. Flipping the last bit twice recovers the original row, so the flip is a bijection and preserves uniformity. Thus the challenge is uniform for either value of $\beta$ and the second stage succeeds with probability $1/2$. For DVV's original rule, use $v$ when $\mu_\beta=0$ and a fresh uniform row otherwise. The endpoints again give the real game and success probability $1/2$. For either rule the triangle inequality bounds the advantage by the sum of the three acceptance gaps in \eqref{eq:row-hybrids}.

\emph{Circuit size and depth.} Fix the adversary's coins, $\beta$ and the auxiliary randomness independent of the input to each comparison. The two adversary stages run in sequence, contributing at most $2d$ levels and $2\lambda^{\eta_d h}$ gates in total. Forming $t^\top L$ in the first comparison, preparing the challenge and testing the guess together add at most $C$ levels and $\lambda^C$ gates for an absolute integer $C$, by the sparse inner-product construction above and bitwise selection. To keep negations at the leaves, compute each gate and its complement in parallel using De Morgan's laws. This at most doubles the gate count and preserves depth.
Thus each comparison has depth at most $d'=2d+C$ and size at most $4\lambda^{\eta_d h}+2\lambda^C$. Take $\eta_d=\gamma_{d'}/2$. Since $h\to\infty$, this size is at most $\lambda^{\gamma_{d'}h}$ for large $\lambda$. Applying \cref{cor:dvv} and averaging over the fixed coins bounds the sum of the three gaps by $2^{-\Omega(h)}$ with DVV's sampler and by
\[
  3\bigl(\lambda^{-\gamma_{d'}h}+2^{-(\lambda-1)}\bigr)\le\lambda^{-\eta_d h}
\]
with the fixed-weight sampler.
\end{proof}

Since $h=\lceil(\log\lambda)^2\rceil$, the size bound $\lambda^{\eta_d h}$ covers adversaries of size up to $2^{\eta_d(\log\lambda)^3}$. Even the larger of the two advantage bounds is negligible in $\lambda$.

\ifanon\else
\section*{Acknowledgments}

I thank Prashant Nalini Vasudevan for encouraging me to study average-case lower bounds for planted $\kXOR$ and Alexander Golovnev for early discussions of this problem.

I am grateful to Agni Datta for sharing his draft~\cite{Datta} and for our discussions about hidden paths and planted zero sums. His use of a discrete derivative to isolate the contribution of a hidden path inspired the resampling argument in \eqref{eq:derivative}.
\fi

\section*{AI disclosure}

I used OpenAI's ChatGPT to help organize and write the manuscript and to check the explicit parameter range in \cref{sec:range}. Anthropic's Claude assisted with the reference checks.

\small
\bibliographystyle{alphaurl}
\bibliography{refs}

\end{document}